\documentclass[reprint,aps,prb]{revtex4-2}
\usepackage{dcolumn}
\usepackage{bm}%
\usepackage{graphicx,graphics,color,epsfig}
\usepackage{multirow,booktabs}
\usepackage{float}
\usepackage[normalem]{ulem}  
\usepackage{xcolor}
\usepackage{amsmath}
\usepackage{amssymb}
\newcommand\ii{\mathrm{i}}
\newcommand\ee{\mathrm{e}}
\newcommand\dd{\mathrm{d}}
\usepackage{hyperref}
\newcommand\bulk{\text{bulk}}

\begin{document}

\title{Fate of dynamical zero modes and bulk-boundary correspondence in the presence of initial edge modes}

\author{Siyan Lin}
\affiliation{Beijing National Laboratory for Condensed Matter Physics, Institute of Physics, Chinese Academy of Sciences, Beijing 100190, China}
\affiliation{School of Physical Sciences, University of Chinese Academy of Sciences, Beijing 100049, China}

\author{Yongheng Zhu}
\affiliation{Beijing National Laboratory for Condensed Matter Physics, Institute of Physics, Chinese Academy of Sciences, Beijing 100190, China}
\affiliation{School of Physical Sciences, University of Chinese Academy of Sciences, Beijing 100049, China}

\author{Shu Chen}
\thanks{Corresponding author: schen@iphy.ac.cn}
\affiliation{Beijing National Laboratory for Condensed Matter Physics, Institute of Physics, Chinese Academy of Sciences, Beijing 100190, China}
\affiliation{School of Physical Sciences, University of Chinese Academy of Sciences, Beijing 100049, China}

\date{\today}

\begin{abstract}
    Dynamical zero modes (DZMs) of the Loschmidt matrix play a crucial role in the boundary dependence in dynamical quantum phase transitions (DQPTs). In this work, we generalize the bulk-boundary correspondence for the Loschmidt matrix to quenches from topologically nontrivial phases in one-dimensional free-fermion systems with chiral symmetry. We show that although the occupation of initial edge modes can remove DZMs, chiral symmetry provides a mechanism for protecting them, yielding a lower bound on their number that is independent of the initial edge-state preparation. By relating the dynamical winding numbers of the Loschmidt matrix to the static winding numbers of the pre- and postquench Hamiltonians, $\nu_i$ and $\nu_f$, we establish a sufficient condition for the emergence of DZMs, $|\nu_f|>|\nu_i|$, valid in both symmetry classes BDI and AIII. Furthermore, under the assumption of phase ergodicity, we determine the maximum number of protected DZMs in class BDI in terms of the static winding numbers and the number of critical momenta associated with DQPTs. In class AIII, the absence of time-reversal symmetry allows for an odd number of protected DZMs and their unbounded growth in time. Our analytical results are supported by numerical calculations for the extended Su-Schrieffer-Heeger model.
\end{abstract}

\maketitle

\section{Introduction}

The study of quantum many-body systems far from equilibrium has become a central theme in modern condensed matter physics \cite{RevModPhys.83.863,annurev-conmatphys-031016-025451}, driven both by experimental advances in ultracold atoms~\cite{Cheneau2012,Kinoshita2006,Greiner2002}, superconducting qubits~\cite{Liu2026,Mi2022,PhysRevLett.120.050507}, and other platforms~\cite{Choi2017,Jurcevic2014,Richerme2014} and by theoretical developments in quantum thermalization~\cite{PhysRevLett.98.050405,Rigol2008}, nonequilibrium steady states~\cite{PhysRevLett.117.207201,PhysRevLett.107.137201}, and entanglement dynamics~\cite{PhysRevLett.111.127205,PhysRevLett.109.017202,PhysRevLett.121.250601,cxq7-q9pd}. Among the various phenomena arising in nonequilibrium quantum dynamics, dynamical quantum phase transitions (DQPTs) \cite{PhysRevLett.110.135704,Heyl_2018,10.1209/0295-5075/125/26001} have attracted considerable theoretical \cite{PhysRevB.89.161105,PhysRevB.89.125120,PhysRevB.91.155127,PhysRevLett.117.086802,PhysRevB.95.184201,PhysRevB.96.134427,PhysRevB.97.064304,PhysRevA.97.033624,PhysRevB.97.134306,PhysRevLett.123.160603,PhysRevB.104.094311,PhysRevX.11.041018,PhysRevLett.130.100402,PhysRevB.107.134302,PhysRevResearch.5.033178,PhysRevLett.132.220402,PhysRevA.110.042209,srx7-cpl4,qc3w-s38g,wsxd-k6dv} and experimental \cite{PhysRevLett.119.080501,Flaschner2018,PhysRevLett.122.020501,PhysRevApplied.11.044080,karch2025probingquantummanybodydynamics} attention. DQPTs extend the concept of equilibrium phase transitions to the time domain. The central quantity in the theory of DQPTs is the Loschmidt amplitude,
\begin{align}
    \mathcal{G}(t)=
    \langle\Psi_i|\ee^{-\ii H_f t}|\Psi_i\rangle,
\end{align}
which measures the overlap between an initial state $|\Psi_i\rangle$, typically the ground state of a prequench Hamiltonian $H_i$, and the time-evolved state under a postquench Hamiltonian $H_f$. Since the Loschmidt echo $|\mathcal{G}(t)|^2$ generally decays exponentially with the system size $L$, it is convenient to introduce the intensive Loschmidt rate function (LRF),
\begin{align}
    r(t)=-\lim_{L\to\infty}\frac{1}{L}\ln|\mathcal{G}(t)|^2.
\end{align}
DQPTs are characterized by nonanalyticities of the LRF at critical times.

While boundary conditions generally have no influence on conventional thermal phase transitions, they can play an important role in DQPTs \cite{PhysRevLett.123.160603,xdjs-vckl}. In our previous work \cite{xdjs-vckl}, we showed that the LRFs under periodic (PBC) and open (OBC) boundary conditions can differ over finite time intervals even in the thermodynamic limit. For free-fermion systems, the Loschmidt amplitude can be expressed as the determinant of a single-particle matrix $M(t)$, referred to as the Loschmidt matrix \cite{PhysRevB.97.064304}. We attributed the boundary dependence of the LRF to the emergence of zero modes of the Loschmidt matrix under OBC, which we termed dynamical zero modes (DZMs). These modes are characterized by singular values that vanish exponentially with the system size, allowing even a finite number of DZMs to contribute to the LRF in the thermodynamic limit.

The emergence of DZMs bears a close resemblance to that of topological edge modes in equilibrium systems, whose existence is dictated by bulk topological invariants through the bulk-boundary correspondence \cite{PhysRevLett.89.077002,RevModPhys.88.035005}. Beyond equilibrium, considerable effort has been devoted to exploring the topological properties of quantum quench dynamics and their connections to equilibrium topology \cite{PhysRevB.93.085416,PhysRevLett.118.185701,PhysRevB.97.060304,PhysRevLett.121.250601,PhysRevA.100.063624,PhysRevLett.124.160402}. 
Recently, the bulk-boundary correspondence for the Loschmidt matrix was established \cite{sedlmayr2026boundarychangesbulktopological}, relating the number of DZMs to the winding numbers of the Loschmidt matrix itself. Nevertheless, two important questions remain open. First, the existing bulk-boundary correspondence was established under the assumption that the initial Hamiltonian is topologically trivial. When the initial Hamiltonian hosts topological edge modes, their occupation may invalidate this correspondence. It therefore remains unclear whether DZMs remain topologically protected in the presence of initial edge modes. Second, although the topological protection of DZMs has been attributed to the topology of the Loschmidt matrix itself, previous numerical evidence \cite{PhysRevB.97.064304,xdjs-vckl} suggests a connection between the emergence of DZMs and the topology of the pre- and postquench Hamiltonians. A general analytical relation between them, however, has yet to be established.

In this work, we address these questions by generalizing the bulk-boundary correspondence for the Loschmidt matrix to quenches from topologically nontrivial phases in one-dimensional free-fermion systems with chiral symmetry. We identify a chirality protection mechanism for DZMs and establish a lower bound on their number that explicitly involves both the dynamical winding number of the Loschmidt matrix and the static winding number of the initial Hamiltonian (see Eq.~\eqref{eq:generalized_BBC}). By relating the dynamical winding numbers to the static winding numbers of the pre- and postquench Hamiltonians, $\nu_i$ and $\nu_f$, we establish a sufficient condition for the emergence of DZMs, $|\nu_f|>|\nu_i|$. In class BDI, we further determine the maximum number of protected DZMs in terms of $\nu_i$, $\nu_f$, and the number of critical momenta associated with DQPTs under the assumption of phase ergodicity. Our results establish a direct connection between the equilibrium topological invariants of the pre- and postquench Hamiltonians and the bulk-boundary correspondence for the Loschmidt matrix.

The remainder of this paper is organized as follows. In Sec.~\ref{sec:generalized_BBC}, we generalize the bulk-boundary correspondence for the Loschmidt matrix and establish the chirality protection mechanism for DZMs in class BDI. In Sec.~\ref{sec:sufficient_condition}, we establish a sufficient condition for the emergence of DZMs in class BDI and determine the maximum number of protected DZMs under phase ergodicity. In Sec.~\ref{sec:AIII}, we extend the correspondence and the sufficient condition to class AIII. In Sec.~\ref{sec:Examples}, we illustrate our analytical results for both classes using the extended Su-Schrieffer-Heeger (SSH) model. Finally, we summarize our findings in Sec.~\ref{sec:conclusion}.

\section{Generalized bulk-boundary correspondence for the Loschmidt matrix}
\label{sec:generalized_BBC}

In this section, we first briefly review the bulk-boundary correspondence for the Loschmidt matrix in chiral-symmetric systems established in Ref.~\cite{sedlmayr2026boundarychangesbulktopological}, where the initial Hamiltonian is assumed to be topologically trivial. We then extend this correspondence to quenches from topologically nontrivial phases, explicitly accounting for the contribution of initial edge modes.

\subsection{A brief review of the bulk-boundary correspondence for the Loschmidt matrix}

For a number-conserving free-fermion system, the Loschmidt amplitude can be expressed as the determinant of the Loschmidt matrix, $\mathcal{G}(t)=\det M(t)$, with
\begin{align}
    M(t)=\mathbb{I}-C+C\ee^{-\ii H_f t},
\end{align}
where $H_f$ is the postquench single-particle Hamiltonian and $C$ is the single-particle correlation matrix of the initial state, with matrix elements $C_{ij}=\langle\Psi_i|c_j^\dagger c_i|\Psi_i\rangle$. We define a DZM as a singular vector of the Loschmidt matrix under OBC whose singular value decays exponentially with the system size. For an initial ground state at half filling and in the absence of zero-energy edge modes, $C$ is the projection operator onto the negative-energy eigenstates of the initial single-particle Hamiltonian $H_i$,
\begin{align}   C=\sum_{\epsilon_n<0}|\psi_n\rangle\langle\psi_n|,
\end{align}
where $H_i|\psi_n\rangle=\epsilon_n|\psi_n\rangle$.

We assume that both the pre- and postquench Hamiltonians possess chiral symmetry, $\Gamma H_s\Gamma=-H_s~(s=i,f)$, where $\Gamma$ is the chiral symmetry operator satisfying \(\Gamma^2=\mathbb{I}\). The Loschmidt matrix \(M(t)\), however, does not directly inherit the chiral symmetry of the Hamiltonians. To exploit this symmetry, a modified Loschmidt matrix is introduced as
\begin{align}
    \tilde{M}(t)=M(t)\ee^{\ii H_f t/2},
\end{align}
which shares the same singular values as $M(t)$. For a topologically trivial initial Hamiltonian without zero-energy modes, the ground-state correlation matrix at half filling satisfies
\begin{align}
    \Gamma(\mathbb{I}-C)\Gamma=C.
\label{eq:chiral_C}
\end{align}
Together with the chiral symmetry of $H_f$, this relation ensures that $[\Gamma,\tilde{M}(t)]=0$. Consequently, $\tilde{M}(t)$ takes a block-diagonal form in the chiral basis,
\begin{align}
    \tilde{M}(t)=
    \begin{pmatrix}
    M_+(t)&0\\
    0&M_-(t)
    \end{pmatrix}.
\end{align}
For an open chain, each block $M_\pm(t)$ is a truncated Toeplitz matrix up to boundary corrections. Denoting the winding numbers of these two chiral blocks by $I_\pm(t)$, the $K$-splitting theorem yields a lower bound on the number of DZMs,
\begin{align}
    K(t)\geq |I_+(t)|+|I_-(t)|.
    \label{eq:DZM_bound}
\end{align}
This establishes a bulk-boundary correspondence for the Loschmidt matrix. We first focus on systems in class BDI (see Sec.~\ref{sec:AIII} for class AIII), for which $I_+(t)=-I_-(t)$ and therefore $K(t)\geq2|I_+(t)|$. 

Crucially, the above correspondence relies on Eq.~\eqref{eq:chiral_C}, which ensures that the two chiral sectors decouple. To understand the origin of this relation, recall that chiral symmetry maps each eigenstate of energy $E$ onto an eigenstate of energy $-E$. In the absence of zero-energy modes, it therefore maps the occupied subspace onto the unoccupied subspace at half filling, giving rise to Eq.~\eqref{eq:chiral_C}. When the initial Hamiltonian hosts zero-energy edge modes, however, chiral symmetry maps the zero-energy subspace onto itself. In particular, these edge modes can be chosen as eigenstates of $\Gamma$, such that their individual projectors are invariant under conjugation by $\Gamma$. Consequently, chiral symmetry no longer guarantees that the occupied and unoccupied edge subspaces are mapped onto each other. A generic occupation of the edge modes thus violates Eq.~\eqref{eq:chiral_C}, even though both Hamiltonians retain chiral symmetry. The resulting coupling between the two chiral sectors calls into question the validity of the lower bound in Eq.~\eqref{eq:DZM_bound}. This naturally raises the question of whether, and to what extent, DZMs remain topologically protected in the presence of initial edge modes.

\subsection{Loschmidt matrix in the presence of initial edge modes}

We now consider a quench from a topologically nontrivial phase, where the initial Hamiltonian $H_i$ hosts $d_i$ zero-energy edge modes under OBC. We assume that the bulk spectrum remains gapped and neglect the exponentially small energy splitting arising from the hybridization of edge modes at opposite boundaries. Let $\{|e_\alpha\rangle\}_{\alpha=1}^{d_i}$ denote an orthonormal basis of the zero-energy subspace, we introduce the matrix
\begin{align}
    E=\big(|e_1\rangle,\ldots,|e_{d_i}\rangle\big),
\end{align}
such that $EE^\dagger$ is the projection operator onto the zero-energy subspace. The initial correlation matrix can then be decomposed as
\begin{align}
    C=C_{\bulk}+ERE^\dagger,
\end{align}
where
\begin{align}
    C_\bulk=\sum_{\epsilon_n<0}|\psi_n\rangle\langle\psi_n|
\end{align}
is the projection operator onto the occupied bulk states, and $R$ is the correlation matrix restricted to the zero-energy subspace. As a concrete example, consider an initial Hamiltonian $H_i$ hosting two edge modes, $|e_1\rangle$ and $|e_2\rangle$. At half filling, a single particle occupies the zero-energy subspace. For an arbitrary superposition $|\phi\rangle=\alpha|e_1\rangle+\beta|e_2\rangle$, the corresponding edge-state correlation matrix reads
\begin{align}
    R=\begin{pmatrix}
        |\alpha|^2 & \alpha\beta^*\\
        \alpha^*\beta & |\beta|^2
    \end{pmatrix},
\end{align}
such that $ERE^{\dagger}=|\phi\rangle\langle\phi|$. The freedom in choosing $R$ reflects the ground-state degeneracy associated with the initial edge modes.

Since chiral symmetry maps the negative-energy subspace onto the positive-energy subspace, we have
\begin{align}
    \Gamma C_\bulk\Gamma
    =\mathbb{I}-C_\bulk-EE^\dagger.
\end{align}
Moreover, the zero-energy subspace is invariant under $\Gamma$, $\Gamma EE^\dagger\Gamma=EE^\dagger$. It is therefore natural to introduce an auxiliary correlation matrix
\begin{align}
    C_* = C_\bulk+\frac{1}{2}EE^\dagger.
\end{align}
By construction, $C_*$ precisely satisfies
\begin{align}
    \Gamma(\mathbb{I}-C_*)\Gamma=C_*.
    \label{eq:chiral_C_star}
\end{align}
Although $C_*$ does not represent a physical correlation matrix, it provides a convenient reference for separating the contribution of the initial edge-state preparation from the chiral-symmetric part of the correlation matrix.

In terms of $C_*$, the physical correlation matrix reads
\begin{align}
    C=C_*+E\left(R-\frac{1}{2}\mathbb{I}_{d_i}\right)E^\dagger.
    \label{eq:C_star_decomposition}
\end{align}
Substituting Eq.~\eqref{eq:C_star_decomposition} into the modified Loschmidt matrix,
\begin{align}
    \tilde{M}(t)
    &=(\mathbb{I}-C)\ee^{\ii H_f t/2}
    +C\ee^{-\ii H_f t/2}\nonumber\\
    &=\cos\left(\frac{H_f t}{2}\right)
    +\ii(\mathbb{I}-2C)\sin\left(\frac{H_f t}{2}\right),
\end{align}
we obtain
\begin{align}
    \tilde{M}(t)
    &=\tilde{M}_*(t)+\delta\tilde{M}(t),
    \label{eq:M_decomposition}
\end{align}
where
\begin{align}
    \tilde{M}_*(t)
    =\cos\left(\frac{H_f t}{2}\right)+\ii(\mathbb{I}-2C_*)\sin\left(\frac{H_f t}{2}\right)
\end{align}
is the auxiliary modified Loschmidt matrix, and
\begin{align}
    \delta\tilde{M}(t)
    =\ii E (\mathbb{I}_{d_i}-2R) E^\dagger\sin\left(\frac{H_f t}{2}\right).
    \label{eq:M_edge_correction}
\end{align}

Equation~\eqref{eq:M_decomposition} constitutes the central observation of our analysis. By virtue of Eq.~\eqref{eq:chiral_C_star}, the auxiliary matrix $\tilde{M}_*(t)$ retains the block-diagonal structure in the chiral basis,
\begin{align}
    \tilde{M}_*(t)=
    \begin{pmatrix}
        M_{*,+}(t)&0\\
        0&M_{*,-}(t)
    \end{pmatrix}.
\end{align}
Since the initial edge modes are exponentially localized at the boundaries, their contribution leaves the bulk unchanged. Consequently, the winding numbers associated with $\tilde{M}_{*,\pm}(t)$ coincide with those obtained from the translationally invariant bulk Hamiltonians. The bulk-boundary correspondence reviewed above thus applies to the auxiliary matrix, yielding
\begin{align}
    K_*(t)\geq |I_+(t)|+|I_-(t)|,
    \label{eq:K_star_bound}
\end{align}
where $K_*(t)$ denotes the number of DZMs of $\tilde{M}_*(t)$.

On the other hand, all dependence on the initial edge-state preparation is contained in $\delta\tilde{M}(t)$, which generally couples the two chiral sectors. Irrespective of the choice of $R$ and the postquench evolution, its rank is bounded by the dimension of the initial zero-energy subspace,
\begin{align}
    \operatorname{rank}\delta\tilde{M}(t)\leq d_i.
\end{align}
The problem of determining the fate of DZMs in the presence of initial edge modes is thus reduced to studying the stability of the vanishing singular values of $\tilde{M}_*(t)$ under a finite-rank perturbation.

\subsection{Lower bound on the number of DZMs}

To determine the stability of DZMs against the boundary correction in Eq.~\eqref{eq:M_edge_correction}, we first recall the singular-value interlacing theorem for finite-rank perturbations~\cite{THOMPSON197669}. Let $A$ and $B$ be two $N\times N$ matrices with $\operatorname{rank}B\leq r$, and denote the singular values of a matrix $A$ in increasing order by
\begin{align}
    \sigma_1(A)\leq\sigma_2(A)\leq\cdots\leq\sigma_N(A).
\end{align}
The singular values of $A+B$ satisfy
\begin{align}
    \sigma_j(A+B)\leq\sigma_{j+r}(A),
    \label{eq:singular_interlacing}
\end{align}
for $1\leq j\leq N-r$. This inequality follows directly from Weyl's inequality for singular values and the fact that $B$ has at most $r$ nonzero singular values.

Suppose that the auxiliary Loschmidt matrix $\tilde{M}_*(t)$ hosts $K_*(t)$ DZMs, i.e.,
\begin{align}
    \lim_{L\to\infty}\sigma_j[\tilde{M}_*(t)]=0,
    \quad j=1,\ldots,K_*(t),
\end{align}
where $L$ denotes the number of unit cells. Since the rank of the boundary correction $\delta\tilde{M}(t)$ is bounded by $d_i$, applying Eq.~\eqref{eq:singular_interlacing} to Eq.~\eqref{eq:M_decomposition} yields
\begin{align}
    \sigma_j[\tilde{M}(t)]
    \leq\sigma_{j+d_i}[\tilde{M}_*(t)].
\end{align}
It follows that at least $K_*(t)-d_i$ singular values remain vanishing in the thermodynamic limit whenever $K_*(t)>d_i$. Combining this result with Eq.~\eqref{eq:K_star_bound}, we obtain
\begin{align}
    K(t)\geq\max\{0,|I_+(t)|+|I_-(t)|-d_i\},
    \label{eq:rank_bound}
\end{align}
where $K(t)$ denotes the number of DZMs of the physical Loschmidt matrix.

Equation~\eqref{eq:rank_bound} extends the bulk-boundary correspondence to quenches from topologically nontrivial phases. Although the initial edge modes generally couple the two chiral sectors, they can eliminate at most $d_i$ DZMs. In particular, whenever the total absolute winding number exceeds the dimension of the initial zero-energy subspace, the existence of DZMs is guaranteed for any initial edge-state preparation.

The above argument relies solely on the rank of the boundary correction $\delta\tilde{M}(t)$. It does not take into account the spatial localization and chirality of the initial edge modes, which impose additional constraints on their coupling to the DZMs. As we show below, these constraints can lead to a substantially stronger lower bound.

\subsection{Chirality protection of DZMs}

In this section, we derive a stronger lower bound on the number of DZMs by exploiting the chirality and spatial localization of the initial edge modes and the singular vectors associated with the DZMs. To this end, we first recall how the sign of the bulk winding number determines the chirality of topological edge modes at each boundary through the index theorem for Toeplitz matrices. We then apply the same reasoning to the chiral blocks of the auxiliary Loschmidt matrix and show how the relative chirality of the initial edge modes and the left singular vectors can protect DZMs against the boundary correction.

In the eigenbasis of the chiral symmetry operator $\Gamma$, a chiral-symmetric Hamiltonian takes the off-diagonal form
\begin{align}
    H=\begin{pmatrix}
        0&Q\\
        Q^\dagger&0
    \end{pmatrix},
    \qquad
    \Gamma=\begin{pmatrix}
        \mathbb{I}&0\\
        0&-\mathbb{I}
    \end{pmatrix}.
\end{align}
For an infinite chain, the matrix $Q$ is a Toeplitz matrix
\begin{align}
    Q=
    \begin{pmatrix}
    \ddots & \ddots & \ddots & &  &  \\
    \ddots & q_0 & q_{-1} & q_{-2} &  &  \\
    \ddots & q_1 & q_0 & q_{-1} & q_{-2} &  \\
     & q_2 & q_1 & q_0 & q_{-1} & \ddots \\
     &  & q_2 & q_1 & q_0 & \ddots \\
     &  &  & \ddots & \ddots & \ddots
    \end{pmatrix}
\end{align}
where $Q_{ij}=q_{i-j}$. In the SSH model and its generalizations, chiral symmetry coincides with sublattice symmetry, and $q_r$ denotes the hopping amplitude from sublattice $B$ in unit cell $j-r$ to sublattice $A$ in unit cell $j$. The corresponding Toeplitz symbol is defined as
\begin{align}
    q(k)=\sum_{r}q_r\ee^{\ii kr}.
\end{align}
The symbol $q(k)$ coincides with the off-diagonal entry of the bulk Bloch Hamiltonian,
\begin{align}
    h(k)=\begin{pmatrix}
    0&q(k)\\
    q^*(k)&0
    \end{pmatrix}.
    \label{eq:Bloch_ham}
\end{align}
The topological invariant of the Hamiltonian is given by the winding number
\begin{align}
    \nu=\frac{1}{2\pi\ii}\int_{-\pi}^{\pi}
    \dd k\partial_k\ln{q(k)}.
\end{align}

Since the zero-energy subspace of $H$ is invariant under $\Gamma$, the zero-energy eigenstates can be chosen to have definite chirality $\gamma=\pm1$. Specifically, zero-energy eigenstates with positive and negative chirality take the form
\begin{align}
    |\psi_+\rangle=
    \begin{pmatrix}
        |\phi_+\rangle\\
        0
    \end{pmatrix},\qquad 
    |\psi_-\rangle=
    \begin{pmatrix}
        0\\
        |\phi_-\rangle
    \end{pmatrix},
\end{align}
respectively. Substituting this into $H|\psi_\pm\rangle=0$, we obtain
\begin{align}
    Q|\phi_-\rangle=0, \qquad Q^\dagger|\phi_+\rangle=0,  
\end{align}
which means
\begin{align}
    |\phi_-\rangle\in\ker{Q}, \qquad |\phi_+\rangle\in\ker{Q^\dagger},
\end{align}
where $\ker{Q}$ is the kernel of $Q$. 

Consider a semi-infinite chain with a left (right) boundary, and denote the corresponding restriction of $Q$ by $Q_L$ ($Q_R$). According to Gohberg’s index theorem \cite{Bottcher1999}, we have
\begin{align}
    \operatorname{ind}Q_L
    &=\dim\ker Q_L-\dim\ker Q_L^\dagger
    \nonumber\\
    &=n_{-,L}-n_{+,L}=-\nu,\nonumber\\
    \operatorname{ind}Q_R
    &=n_{-,R}-n_{+,R}=\nu,
\end{align}
where $n_{\pm,L(R)}$ denotes the number of zero-energy edge modes with chirality $\pm1$ localized at the left (right) boundary. For a semi-infinite scalar Toeplitz matrix $Q_{L(R)}$, whose entries $q_r$ are scalars, Coburn's lemma \cite{Bottcher1999} states that either $\ker{Q_{L(R)}}$ or $\ker{Q^\dagger_{L(R)}}$ is trivial. If $\nu>0$, we have
\begin{align}
    n_{-,L}=n_{+,R}=0,\qquad n_{+,L}=n_{-,R}=\nu. 
\end{align}
Conversely, if $\nu<0$, we have
\begin{align}
    n_{+,L}=n_{-,R}=0,\qquad
    n_{-,L}=n_{+,R}=|\nu|=-\nu.
\end{align}
Thus, the magnitude of the winding number determines the number of edge modes at each boundary, while its sign determines their chirality. In particular, the initial Hamiltonian $H_i$ hosts $d_i=2|\nu_i|$ edge modes in the thermodynamic limit, whose chiralities are given by
\begin{align}
    \gamma_{e,L}=\operatorname{sgn}(\nu_i),\qquad 
    \gamma_{e,R}=-\operatorname{sgn}(\nu_i).
    \label{eq:initial_edge_chirality}
\end{align}

The same reasoning can be applied to determine the chirality of the DZMs of the auxiliary Loschmidt matrix $\tilde{M}_*(t)$. Let $|u_n\rangle$ and $|v_n\rangle$ denote the left and right singular vectors corresponding to the singular value $\sigma_n$, respectively, such that
\begin{align}
    \tilde{M}_*(t)|v_n\rangle
    &=\sigma_n|u_n\rangle,
    \nonumber\\
    \tilde{M}_*^\dagger(t)|u_n\rangle
    &=\sigma_n|v_n\rangle.
\end{align}
Since $[\Gamma,\tilde{M}_*(t)]=0$, both the left and right singular vectors can be chosen to have definite chirality. In what follows, we focus on the left singular vectors, whose overlap with the initial edge modes determines whether the corresponding DZMs are protected against the boundary correction.

Applying Gohberg's index theorem to each chiral block separately, we obtain
\begin{align}
    \operatorname{ind}M_{*,\pm,L}(t)&=\dim\ker M_{*,\pm,L}(t)-\dim\ker M^\dagger_{*,\pm,L}(t)\nonumber\\
    &=-I_\pm(t),\nonumber\\
    \operatorname{ind}M_{*,\pm,R}(t)&=\dim\ker M_{*,\pm,R}(t)-\dim\ker M^\dagger_{*,\pm,R}(t)\nonumber\\
    &=I_\pm(t),
\end{align}
Since we are considering systems in class BDI, we have $I_+(t)=-I_-(t)$. We first consider the case $I_+(t)>0$. The left singular vectors associated with zero singular values belong to $\ker{M^\dagger_{*,\pm,L(R)}(t)}$, and therefore we have
\begin{align}
    \dim\ker{M^\dagger_{*,+,L}(t)}\geq I_+(t),\nonumber\\
    \dim\ker{M^\dagger_{*,-,R}(t)}\geq I_+(t).
\end{align}
Note that Coburn's lemma is inapplicable here, since $M_{*,\pm,L(R)}(t)$ differ from scalar Toeplitz matrices by compact boundary corrections. Consequently, the index theorem determines only a lower bound on the number of DZMs. We call these $2I_+(t)$ left singular zero modes of $\tilde{M}_*$ whose emergence is guaranteed by the index theorem as index-protected left singular zero modes. Hence, the index-protected left singular zero modes carry positive chirality at the left boundary and negative chirality at the right boundary. The assignment is reversed for $I_+(t)<0$. In analogy with Eq.~\eqref{eq:initial_edge_chirality}, we thus obtain
\begin{align}
    \gamma_{u,L}=\operatorname{sgn}[I_+(t)],\qquad
    \gamma_{u,R}=-\operatorname{sgn}[I_+(t)].
    \label{eq:DZM_chirality}
\end{align}

Having established the chirality of both the initial edge modes and the left singular zero modes, we are now in a position to examine their coupling. From Eqs.~\eqref{eq:M_decomposition} and \eqref{eq:M_edge_correction}, we obtain
\begin{align}
    \tilde{M}^\dagger(t)|u_n\rangle
    =\sigma_n|v_n\rangle-\ii\sin\left(\frac{H_ft}{2}\right)
    E(\mathbb{I}_{d_i}-2R)E^\dagger|u_n\rangle.
\end{align}
Since $(\mathbb{I}_{d_i}-2R)^2=\mathbb{I}_{d_i}$ and $E^\dagger E=\mathbb{I}_{d_i}$, it follows that
\begin{align}
    \|\tilde{M}^\dagger(t)|u_n\rangle\|
    \leq \sigma_n+\|E^\dagger|u_n\rangle\|,
\end{align}
where $\|\cdot\|$ is the norm of a vector or a matrix. Hence, a sufficient condition for a DZM of $\tilde{M}_*(t)$ to survive the boundary correction $\delta \tilde{M}(t)$ is that its left singular vector be orthogonal to the initial edge-state subspace in the thermodynamic limit,
\begin{align}
    \lim_{L\to\infty}\|E^\dagger|u_n\rangle\|=0.
    \label{eq:DZM_orthogonality}
\end{align}
More generally, denoting by $U=(|u_1\rangle,\ldots,|u_n\rangle)$ the matrix of $n$ orthonormal left singular vectors of $\tilde{M}_*(t)$ with vanishing singular values, these zero modes survive under the perturbation $\delta\tilde{M}(t)$ if $\lim_{L\to\infty}\|E^\dagger U\|=0$. 

Comparing Eqs.~\eqref{eq:initial_edge_chirality} and \eqref{eq:DZM_chirality}, we find that whenever $\nu_i I_+(t)<0$, the initial edge modes and the index-protected left singular zero modes localized at the same boundary carry opposite chiralities and therefore their overlap vanishes. Meanwhile, the overlap between modes localized at opposite boundaries vanishes in the thermodynamic limit owing to their spatial separation. Together, these two properties ensure that Eq.~\eqref{eq:DZM_orthogonality} is satisfied for all index-protected left singular zero modes. Consequently, when $\nu_i I_+(t)<0$, we have
\begin{align}
    K(t)\geq 2|I_+(t)|.
\end{align}
Remarkably, the original lower bound in Eq.~\eqref{eq:DZM_bound} remains valid even when the initial edge-state preparation breaks the block-diagonal structure of the modified Loschmidt matrix.

Conversely, when $\nu_i I_+(t)>0$, the initial edge modes and the index-protected left singular zero modes localized at the same boundary carry the same chirality. Their coupling is therefore allowed by symmetry, and the bound in Eq.~\eqref{eq:rank_bound} gives
\begin{align}
    K(t)\geq
    2\max\{0,|I_+(t)|-|\nu_i|\}.
\end{align}
Combining the two cases, we arrive at
\begin{align}
    K(t)\geq
    K_{\text{prot}}(t)=|I_+(t)|+|I_+(t)-\nu_i|-|\nu_i|.
    \label{eq:generalized_BBC}
\end{align}
Here, $K_{\text{prot}}$ denotes the minimum number of DZMs protected by the index theorem and the chirality constraints, irrespective of the initial edge-state preparation. Additional DZMs may emerge for particular edge-state preparations, as we will demonstrate for a quench in class AIII in Sec.~\ref{sec:Examples}.

Equation~\eqref{eq:generalized_BBC} establishes a generalized bulk-boundary correspondence for the Loschmidt matrix in the presence of initial topological edge modes. The lower bound is determined entirely by the static winding number of the initial Hamiltonian and the dynamical winding number of the bulk Loschmidt matrix. For $\nu_i=0$, it reduces to $K(t)\geq2|I_+(t)|$. For $\nu_i\neq0$, the relative sign of the two winding numbers determines whether chirality protects the DZMs against the boundary correction.


\section{Topological criteria for the emergence and number of DZMs}
\label{sec:sufficient_condition}

The generalized bulk-boundary correspondence established in the previous section provides a lower bound on the number of DZMs at a given time. It remains to determine whether the emergence of DZMs can be predicted solely from the topological invariants of the pre- and postquench Hamiltonians, without explicitly evaluating the time-dependent winding numbers. In this section, we derive an analytical expression for the dynamical winding number in terms of the critical momenta of the quench and establish a sufficient condition for the emergence of DZMs.

\subsection{Dynamical winding number}

The pre- and postquench Bloch Hamiltonians in the form of Eq.~\eqref{eq:Bloch_ham} can be parametrized as
\begin{align}
    h_s(k)=\epsilon_s(k)
    \begin{pmatrix}
        0&\ee^{\ii\phi_s(k)}\\
        \ee^{-\ii\phi_s(k)}&0
    \end{pmatrix},
    \qquad s=i,f,
\end{align}
where $\epsilon_s(k)=|q_s(k)|$ and $\phi_s(k)=\arg q_s(k)$. The corresponding static winding numbers are given by
\begin{align}
    \nu_s=\frac{1}{2\pi}\int_{-\pi}^{\pi}
    \dd k\partial_k\phi_s(k).
\end{align}
Introducing the relative phase
$\theta(k)=\phi_i(k)-\phi_f(k)$, we obtain
\begin{align}
    \frac{1}{2\pi}\int_{-\pi}^{\pi}
    \dd k\partial_k\theta(k)=\nu_i-\nu_f.
    \label{eq:relative_winding}
\end{align}

At half filling, the bulk correlation matrix is given by $C(k)=[\mathbb{I}-h_i(k)/\epsilon_i(k)]/2$. Substituting it into the modified Loschmidt matrix, we obtain
\begin{align}
    \tilde{m}(k,t)=
    \begin{pmatrix}
        m_+(k,t)&0\\
        0&m_-(k,t)
    \end{pmatrix},
\end{align}
where
\begin{align}
    m_\pm(k,t)=c_k(t)+\ii s_k(t)\ee^{\pm\ii\theta(k)},
\end{align}
with $c_k(t)=\cos[\epsilon_f(k)t/2]$ and $s_k(t)=\sin[\epsilon_f(k)t/2]$. The winding numbers of the two chiral sectors are defined as
\begin{align}
    I_\pm(t)=\frac{1}{2\pi\ii}\int_{-\pi}^{\pi}
    \dd k\partial_k\ln m_\pm(k,t).
\end{align}
For systems in class BDI, we have $q_s(-k)=q_s^*(k)$ and hence $m_+(-k,t)=m_-(k,t)$. It follows that $I_+(t)=-I_-(t)$, justifying the assumption made in the preceding section. Hereafter, we denote $I(t)=\left[I_+(t)-I_-(t)\right]/2=I_+(t)$. 

To evaluate $I(t)$, we introduce an auxiliary complex function
\begin{align}
    g(k,t)=m_+(k,t)m_-^*(k,t)=c_k^2(t)+s_k^2(t)\ee^{2\ii\theta(k)}.
    \label{eq:auxiliary_g}
\end{align}
By the additivity of winding numbers, we have
\begin{align}
    \operatorname{wind}g
    =I_+(t)-I_-(t)=2I(t),
    \label{eq:g_winding}
\end{align}
The winding number of $g(k,t)$ can be evaluated by counting the oriented crossings of the negative real axis as $k$ traverses the Brillouin zone. From Eq.~\eqref{eq:auxiliary_g}, its real and imaginary parts are given by
\begin{align}
    \operatorname{Re}g(k,t)
    &=c_k^2(t)+s_k^2(t)\cos[2\theta(k)],
    \nonumber\\
    \operatorname{Im}g(k,t)
    &=s_k^2(t)\sin[2\theta(k)].
\end{align}
A crossing of the negative real axis requires $\operatorname{Im}g(k,t)=0$ and $\operatorname{Re}g(k,t)<0$. These two conditions can be simultaneously satisfied only at momenta $k_a$ obeying
\begin{align}
    \cos\theta(k_a)=0,
    \label{eq:critical_momenta}
\end{align}
for which
\begin{align}
    g(k_a,t)=\cos(\epsilon_a t),
\end{align}
where $\epsilon_a=\epsilon_f(k_a)$. The momenta $k_a$ are precisely the critical momenta associated with DQPTs, as can also be seen from the momentum-resolved Loschmidt amplitude
\begin{align}
    \mathcal{G}_k(t)
    &=\det\tilde{m}(k,t)
    \nonumber\\
    &=\cos[\epsilon_f(k)t]
    +\ii\cos\theta(k)\sin[\epsilon_f(k)t].
\end{align}
The corresponding critical times are given by
\begin{align}
    t_{a,n}=\frac{(2n+1)\pi}{2\epsilon_a},
    \qquad n=0,1,\ldots.
\end{align}
Thus, as $k$ traverses the Brillouin zone, the trajectory of $g(k,t)$ crosses the real axis at each critical momentum $k_a$, with the crossing occurring on the negative real axis whenever $\operatorname{Re}g(k_a,t)=\cos(\epsilon_a t)<0$. The orientation of each such crossing is determined by
\begin{align}
    \left.\partial_k\operatorname{Im}g(k,t)
    \right|_{k=k_a}
    =-2s_{k_a}^2(t)\theta'(k_a).
\end{align}
Since a downward (upward) crossing of the negative real axis contributes $+1$ ($-1$) to the winding number, we associate each critical momentum with an orientation
\begin{align}
    \chi_a=\operatorname{sgn}[\theta'(k_a)].
\end{align}
Counting all oriented crossings of the negative real axis over the entire Brillouin zone and recalling Eq.~\eqref{eq:g_winding}, we arrive at
\begin{align}
    I(t)=\frac{1}{2}\sum_{a=1}^{n_c}
    \chi_a\Theta[-\cos(\epsilon_a t)],
    \label{eq:I_critical_momenta}
\end{align}
where $n_c$ denotes the total number of critical momenta in the Brillouin zone $[-\pi,\pi)$ and $\Theta(x)$ is the Heaviside step function. Equation~\eqref{eq:I_critical_momenta} reveals that the dynamical winding number is entirely determined by the orientations and postquench energies of the critical momenta, and each critical momentum contributes either zero or $\chi_a/2$ to $I(t)$.

\subsection{Sufficient condition for the emergence of DZMs}

We next establish a relation between the dynamical winding number and the static topological invariants of the pre- and postquench Hamiltonians. To this end, consider the winding number of $\ee^{2\ii\theta(k)}$. According to Eq.~\eqref{eq:relative_winding}, we have
\begin{align}
    \operatorname{wind}\ee^{2\ii\theta(k)}
    =2(\nu_i-\nu_f).
\end{align}
On the other hand, the trajectory of $\ee^{2\ii\theta(k)}$ crosses the negative real axis precisely at the critical momenta defined by Eq.~\eqref{eq:critical_momenta}, with the orientation of each crossing given by $\chi_a$. Counting these crossings over the Brillouin zone yields
\begin{align}
    \operatorname{wind}\ee^{2\ii\theta(k)}
    =\sum_{a=1}^{n_c}\chi_a.
\end{align}
Comparing the above two expressions, we obtain
\begin{align}
    \sum_{a=1}^{n_c}\chi_a=2(\nu_i-\nu_f).
    \label{eq:sum_orientation}
\end{align}
Thus, while the total number of critical momenta may depend on the microscopic details of the quench, their signed sum is fixed by the change in the static winding number.

We now consider the long-time average of the dynamical winding number,
\begin{align}
    \overline{I}
    =\lim_{T\to\infty}\frac{1}{T}
    \int_0^T \dd tI(t).
\end{align}
Since each term in Eq.~\eqref{eq:I_critical_momenta} is a periodic function satisfying
\begin{align}
    \lim_{T\to\infty}\frac{1}{T}
    \int_0^T \dd t
    \Theta[-\cos(\epsilon_a t)]
    =\frac{1}{2},
\end{align}
it follows from Eq.~\eqref{eq:sum_orientation} that
\begin{align}
    \overline{I}
    =\frac{1}{4}\sum_{a=1}^{n_c}\chi_a
    =\frac{\nu_i-\nu_f}{2}.
\end{align}
Remarkably, although the instantaneous winding number depends on the postquench dispersion, its long-time average is determined entirely by the topological invariants of the two Hamiltonians. 

We are now in a position to establish a sufficient condition for the emergence of DZMs. Recall the number of protected DZMs is given by $K_{\text{prot}}(t)=|I(t)|+|I(t)-\nu_i|-|\nu_i|$. Taking the long-time average and using $\int_0^T{|f(t)|\dd t}\geq\left|\int_0^Tf(t)\dd t\right|$, we obtain
\begin{align}
    \overline{K_\text{prot}}
    &\geq |\overline{I}|
    +|\overline{I}-\nu_i|-|\nu_i|
    \nonumber\\
    &=\frac{|\nu_i-\nu_f|+|\nu_i+\nu_f|}{2}
    -|\nu_i|
    \nonumber\\
    &=\max\{0,|\nu_f|-|\nu_i|\}.
\end{align}
Consequently, whenever
\begin{align}
    |\nu_f|>|\nu_i|,
    \label{eq:DZM_sufficient_condition}
\end{align}
the time-averaged number of protected DZMs is strictly positive, guaranteeing the emergence of DZMs over finite time intervals for any initial edge-state preparation.

Equation~\eqref{eq:DZM_sufficient_condition} provides a purely topological criterion for the emergence of DZMs. In contrast to the condition $\nu_i\neq\nu_f$ for the existence of topologically enforced DQPTs in two-band chiral-symmetric systems \cite{PhysRevB.91.155127}, the above criterion distinguishes between the forward and reverse quenches. In particular, a quench towards a phase with a larger absolute winding number necessarily exhibits DZMs under OBC. We emphasize that Eq.~\eqref{eq:DZM_sufficient_condition} is a sufficient but not necessary condition, since quenches with $|\nu_f|\leq|\nu_i|$ may also exhibit DZMs depending on the quench parameters and the initial edge-state preparation.

\subsection{Phase ergodicity and the maximum number of protected DZMs}

While the time-averaged dynamical winding number provides a sufficient condition for the emergence of DZMs, further information about their number can be obtained by examining the range of values accessible to $I(t)$ during the time evolution. In this subsection, we determine the maximum number of protected DZMs over time, i.e. $\max_t{K_{\text{prot}}(t)}$, under the assumption of phase ergodicity.

Owing to time-reversal symmetry, the critical momenta occur in pairs $\pm k_a$ with identical postquench energies and orientations,
\begin{align}
    \epsilon_f(-k_a)&=\epsilon_f(k_a),\nonumber\\
    \theta'(-k_a)&=\theta'(k_a).
\end{align}
We therefore restrict the summation in Eq.~\eqref{eq:I_critical_momenta} to the positive half of the Brillouin zone and obtain
\begin{align}
    I(t)=\sum_{a=1}^{n_c/2}
    \chi_a\Theta[-\cos(\epsilon_a t)].
    \label{eq:I_half_BZ}
\end{align}
Let $n_+$ and $n_-$ denote the numbers of critical momenta in $(0,\pi)$ with positive and negative orientations, respectively. From Eq.~\eqref{eq:sum_orientation}, we have
\begin{align}
    n_++n_-&=\frac{n_c}{2},\nonumber\\
    n_+-n_-&=\nu_i-\nu_f,
\end{align}
which yield
\begin{align}
    n_\pm=\frac{n_c}{4}
    \pm\frac{\nu_i-\nu_f}{2}.
\end{align}
Since each Heaviside function in Eq.~\eqref{eq:I_half_BZ} takes either zero or unity, the dynamical winding number is bounded by
\begin{align}
    -n_-\leq I(t)\leq n_+.
    \label{eq:I_range}
\end{align}

Whether the two bounds in Eq.~\eqref{eq:I_range} can be attained depends on the postquench energies \(\{\epsilon_a\}\). We assume that these energies are rationally independent, such that the phases \(\epsilon_a t\) uniformly explore all possible phase configurations in the long-time limit, a property we refer to as phase ergodicity \cite{PhysRevLett.117.086802}. Under this assumption, every possible combination of signs of \(\{\cos(\epsilon_a t)\}\) is realized during the time evolution, allowing both bounds in Eq.~\eqref{eq:I_range} to be attained. In particular, the maximum value of $I(t)$ is attained when
\begin{align}
    \cos(\epsilon_a t)<0,\quad&\chi_a=+1,\nonumber\\
    \cos(\epsilon_a t)>0,\quad&\chi_a=-1,
\end{align}
such that all critical momenta with positive orientation contribute to $I(t)$, while those with negative orientation do not. Reversing these conditions gives the minimum value of $I(t)$. Consequently, both bounds in Eq.~\eqref{eq:I_range} are attained, and we obtain
\begin{align}
    I_{\max}&=\frac{\nu_i-\nu_f}{2}
    +\frac{n_c}{4},\qquad 
    I_{\min}=\frac{\nu_i-\nu_f}{2}
    -\frac{n_c}{4}.
    \label{eq:I_extrema}
\end{align}
Interestingly, the two extrema are symmetric about the time-averaged winding number $\overline{I}=(\nu_i-\nu_f)/2$, with their separation determined entirely by the total number of critical momenta, $I_{\max}-I_{\min}=n_c/2$.

We now determine the maximum number of protected DZMs guaranteed by the generalized bulk-boundary correspondence. To this end, we rewrite the lower bound in Eq.~\eqref{eq:generalized_BBC} as
\begin{align}
    K_{\mathrm{prot}}(t)
    =\max\{0,|2I(t)-\nu_i|-|\nu_i|\}.
    \label{eq:Kprot_I(t)_BDI}
\end{align}
Since $|2I(t)-\nu_i|$ attains its maximum at either $I_{\max}$ or $I_{\min}$, it follows from Eq.~\eqref{eq:I_extrema} that
\begin{align}
    \max_t\left[|2I(t)-\nu_i|-|\nu_i|\right]
    =\frac{n_c}{2}+|\nu_f|-|\nu_i|.
\end{align}
The right-hand side is necessarily nonnegative, since
\begin{align}
    \frac{n_c}{2}\geq|\nu_i-\nu_f|
    \geq|\nu_i|-|\nu_f|.
\end{align}
We thus obtain
\begin{align}
    K^{\max}_{\text{prot}}
    =\max_t K_{\mathrm{prot}}(t)
    =\frac{n_c}{2}+|\nu_f|-|\nu_i|.
    \label{eq:maximum_DZMs}
\end{align}
This result establishes a direct connection between the maximum number of protected DZMs, the number of critical momenta, and the static topological invariants of the two Hamiltonians. Under the assumption of phase ergodicity, these three quantities are sufficient to determine the maximum number of protected DZMs guaranteed by the bulk-boundary correspondence, independently of the initial edge-state preparation. 
In particular, DZMs must emerge whenever
\begin{align}
    \frac{n_c}{2}>|\nu_i|-|\nu_f|.
\end{align}
This criterion extends Eq.~\eqref{eq:DZM_sufficient_condition} to quenches for which the absolute winding number remains unchanged or decreases. Even in these cases, sufficiently many critical momenta can give rise to dynamical winding numbers whose associated DZMs cannot be entirely eliminated by the initial edge modes.

\section{Extension to symmetry class AIII}
\label{sec:AIII}

So far we have considered systems in class BDI, where the winding numbers of the two chiral sectors satisfy $I_+(t)=-I_-(t)$. Now we extend our results to systems in symmetry class AIII, where chiral symmetry is preserved but time-reversal symmetry is absent. In this case, the relation $I_+(t)=-I_-(t)$ does not hold in general. Nevertheless, the chirality protection mechanism established in Sec.~\ref{sec:generalized_BBC} remains applicable to each chiral sector separately.

Let $s=\pm1$ label the two chiral sectors. According to the index theorem, the $|I_s(t)|$ index-protected left singular zero modes in sector $s$ are localized at the left (right) boundary when $I_s(t)>0$ ($I_s(t)<0$). Comparing their chirality with that of the initial edge modes in Eq.~\eqref{eq:initial_edge_chirality}, we find that whenever $s\nu_i I_s(t)<0$, all $|I_s(t)|$ modes are protected by chirality. Otherwise, at most $|\nu_i|$ of these modes can be removed by the boundary correction. Summing the contributions from both chiral
sectors, we obtain
\begin{align}
    K(t)&\geq K_{\mathrm{prot}}(t)=\frac{1}{2}\sum_{s=\pm1}\left(|I_s(t)|+|I_s(t)-s\nu_i|-|\nu_i|\right).
    \label{eq:generalized_BBC_AIII}
\end{align}
For $I_+(t)=-I_-(t)$, Eq.~\eqref{eq:generalized_BBC_AIII} reduces to Eq.~\eqref{eq:generalized_BBC}.

We next show that the sufficient condition in Eq.~\eqref{eq:DZM_sufficient_condition} also holds for class AIII. To this end, we introduce $I(t)=\left[I_+(t)-I_-(t)\right]/2$. For systems in class AIII, $I(t)\neq I_+(t)$ in general. Since the winding number of the auxiliary function $g(k,t)$ defined in Eq.~\eqref{eq:auxiliary_g} is $2I(t)$ irrespective of time-reversal symmetry, Eq.~\eqref{eq:I_critical_momenta} remains valid. Consequently, we have $\overline{I}=(\nu_i-\nu_f)/2$. Applying the triangle inequality $|x|+|y|\geq|x-y|$ to Eq.~\eqref{eq:generalized_BBC_AIII} yields
\begin{align}
    K_{\mathrm{prot}}(t)
    \geq |I(t)|+|I(t)-\nu_i|-|\nu_i|.
\end{align}
Note that, unlike in class BDI, where the equality holds identically (Eq.~\eqref{eq:Kprot_I(t)_BDI}), the right-hand side provides only a lower bound on $K_{\mathrm{prot}}(t)$ in class AIII. Following the same reasoning as in class BDI, we conclude that the emergence of DZMs is guaranteed whenever
\begin{align}
    |\nu_f|>|\nu_i|.
\end{align}
Thus, the sufficient condition for the emergence of DZMs is independent of time-reversal symmetry.

We finally remark that, in class AIII, Eq.~\eqref{eq:I_critical_momenta} imposes a bound only on the difference $I_+(t)-I_-(t)$. In the absence of time-reversal symmetry, the two winding numbers are not constrained to have opposite signs and can grow unboundedly in the same direction while their difference remains bounded. According to Eq.~\eqref{eq:generalized_BBC_AIII}, the number of protected DZMs can therefore become arbitrarily large in the thermodynamic limit. Consequently, the expression for the maximum number of protected DZMs in Eq.~\eqref{eq:maximum_DZMs} does not generally apply to class AIII.

\section{Examples}
\label{sec:Examples}

\subsection{Class BDI}

\begin{table}
    \centering
    \caption{Representative quench protocols in the extended SSH model in class BDI. The initial and final Hamiltonians are specified by the hopping parameters $(t_c,t_d)$. The corresponding static winding numbers, the total number of critical momenta $n_c$ in the Brillouin zone, and the maximum number of protected DZMs $K_{\mathrm{prot}}^{\max}$ predicted by Eq.~\eqref{eq:maximum_DZMs} are listed for each protocol.}
    \label{table}
    \footnotesize
    \setlength{\tabcolsep}{2.5pt}
    \renewcommand{\arraystretch}{1.1}
    \begin{ruledtabular}
    \begin{tabular}{@{}cccccc@{}}
     & Initial & Final & $\nu_i\to\nu_f$ & $n_c$ & $K^{\max}_{\text{prot}}$ \\
    \hline
    (a) & $(-0.5,1.5)$ & $(2,-0.5)$ & $1\to0$ & 6 & 2 \\
    (b) & $(-3,-0.5)$ & $(-0.5,-3)$ & $-1\to2$ & 6 & 4 \\
    (c) & $(-0.5,-3)$ & $(-3,-0.5)$ & $2\to-1$ & 6 & 2 \\
    (d) & $(2.5,3)$ & $(0,-3)$ & $2\to2$ & 4 & 2 \\
    (e) & $(0.5,1)$ & $(0.5,2)$ & $1\to2$ & 2 & 2 \\
    (f) & $(0.5,2)$ & $(0.5,1)$ & $2\to1$ & 2 & 0 \\
    \end{tabular}
    \end{ruledtabular}
\end{table}

In this section, we use the extended SSH model \cite{PhysRevB.89.085111,Maffei_2018,PhysRevB.110.054312} as an example to illustrate our findings. The Hamiltonian of the extended SSH model is
\begin{align}
    H=\sum_j&\left(t_ac_{j,A}^\dagger c_{j,B}+t_bc_{j,B}^\dagger c_{j+1,A}\right.\nonumber\\
    &\left.+t_cc_{j,A}^\dagger c_{j+1,B}+t_dc_{j,B}^\dagger c_{j+2,A}+\text{H.c.}\right),
    \label{eq:ESSH}
\end{align}
where $t_\alpha~(\alpha=a,b,c,d)$ are hopping amplitudes, $A$ and $B$ label two sublattices, and H.c. represents the Hermitian conjugate. The number of unit cells is $L$. When the hopping amplitudes $t_\alpha$ are real numbers, the model belongs to symmetry class BDI. For simplicity, we fix $t_a=t_b=-1$. This model exhibits a rich phase diagram \cite{PhysRevB.110.054312} and therefore allows us to study quench dynamics between different topological phases. The quench protocols considered in this section are summarized in Table~\ref{table}. Unless otherwise stated, we choose the initially occupied edge modes to be those localized at the left boundary.

\begin{figure}
    \centering
    \includegraphics[width=0.48\linewidth]{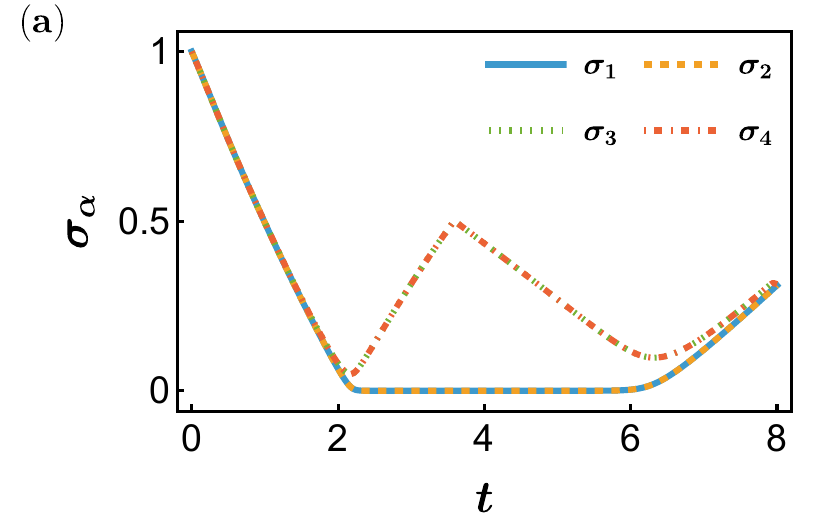}
    \includegraphics[width=0.48\linewidth]{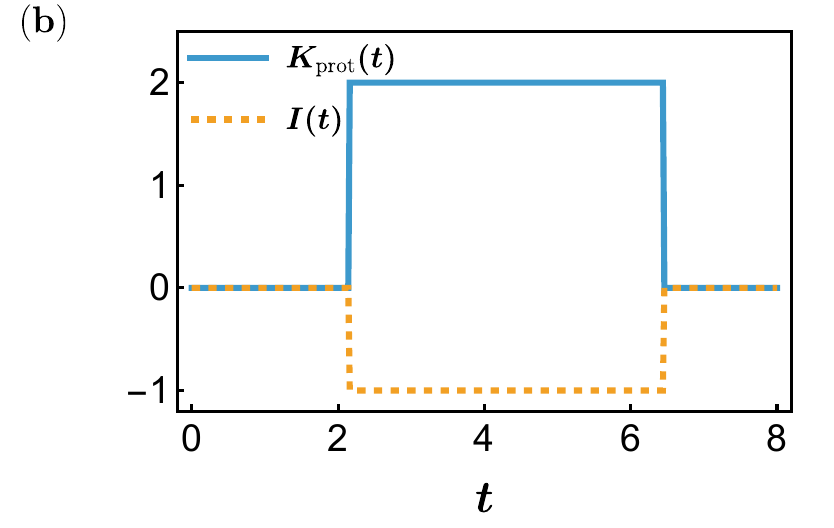}
    \includegraphics[width=0.48\linewidth]{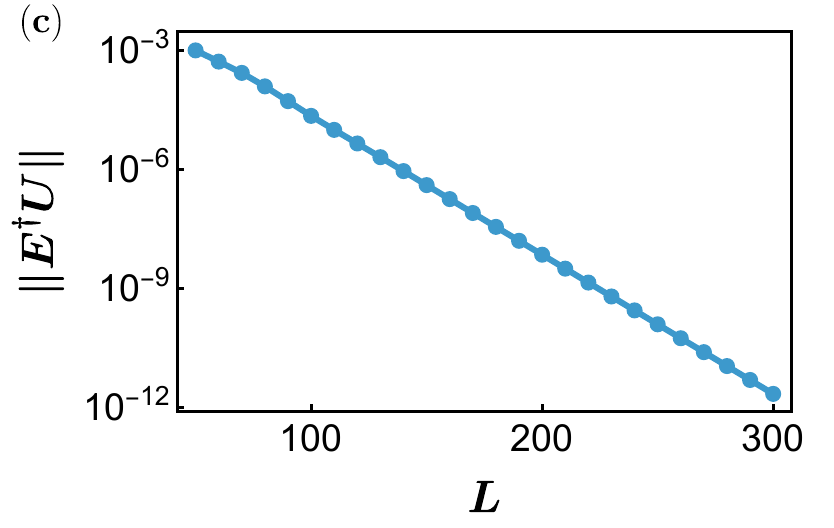}
    \includegraphics[width=0.48\linewidth]{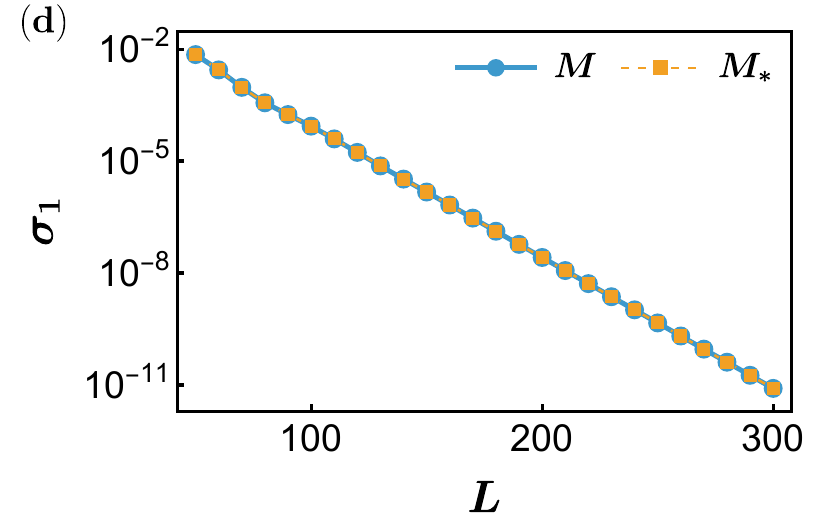}
    \caption{Chirality protection of DZMs following a quench from $\nu_i=1$ to $\nu_f=2$ in the extended SSH model in class BDI, corresponding to protocol (e) in Table~\ref{table}. (a) The four smallest singular values of the Loschmidt matrix $M(t)$ under OBC. (b) The number of protected DZMs $K_{\mathrm{prot}}(t)$ and the dynamical winding number $I(t)$ as functions of time. (c) Finite-size scaling of the overlap $\|E^\dagger U\| $ between the initial edge-state subspace and the left singular subspace associated with the two DZMs of $\tilde{M}_*(t)$. (d) Finite-size scaling of the smallest singular value $\sigma_1$ of the physical and auxiliary Loschmidt matrices, $M(t)$ and $M_*(t)$, respectively. The two curves in panel (d) overlap within numerical accuracy. The system size is $L=300$ in panels (a) and (b), and the time is fixed at $t=4$ in panels (c) and (d).}
    \label{figure1}
\end{figure}

We first consider a quench from $\nu_i=1$ to $\nu_f=2$ (protocol (e) in Table~\ref{table}), which satisfies the sufficient condition for the emergence of DZMs in Eq.~\eqref{eq:DZM_sufficient_condition}. In Fig.~\ref{figure1}(a) we show the four smallest singular values of the Loschmidt matrix $M(t)$ as functions of time. Between the first two critical times, $t_{c,1}\simeq 2.15$ and $t_{c,2}\simeq 6.44$, the two smallest singular values become nearly zero and are separated from the remaining singular values by a finite gap, indicating the emergence of two DZMs. As shown in Fig.~\ref{figure1}(b), $K_{\mathrm{prot}}(t)$ precisely reproduces the number of DZMs observed numerically. Throughout this time interval, $I(t)=-1$, such that $\nu_i I(t)<0$, suggesting that both DZMs of the auxiliary Loschmidt matrix $M_*(t)$ are protected by chirality. To verify this mechanism, we plot $\|E^\dagger U\|$ as a function of the system size $L$ in Fig.~\ref{figure1}(c), where the columns of $E$ are edge modes of the prequench Hamiltonian and those of $U$ are the two left singular vectors of the auxiliary Loschmidt matrix $M_*(t)$ associated with vanishing singular values. The overlap decays exponentially with $L$, demonstrating that the two subspaces become orthogonal in the thermodynamic limit, as required by Eq.~\eqref{eq:DZM_orthogonality}. Furthermore, Fig.~\ref{figure1}(d) compares the finite-size scaling of the smallest singular values of $M(t)$ and $M_*(t)$. The two curves are practically indistinguishable and exhibit the same exponential decay with $L$, providing further evidence that the DZMs of the auxiliary Loschmidt matrix survive the boundary correction due to chirality protection.

\begin{figure}
    \centering
    \includegraphics[width=0.48\linewidth]{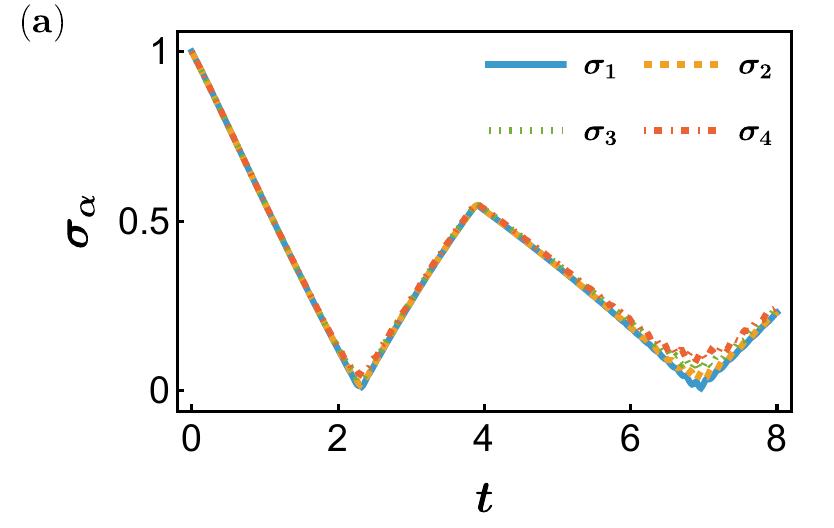}
    \includegraphics[width=0.48\linewidth]{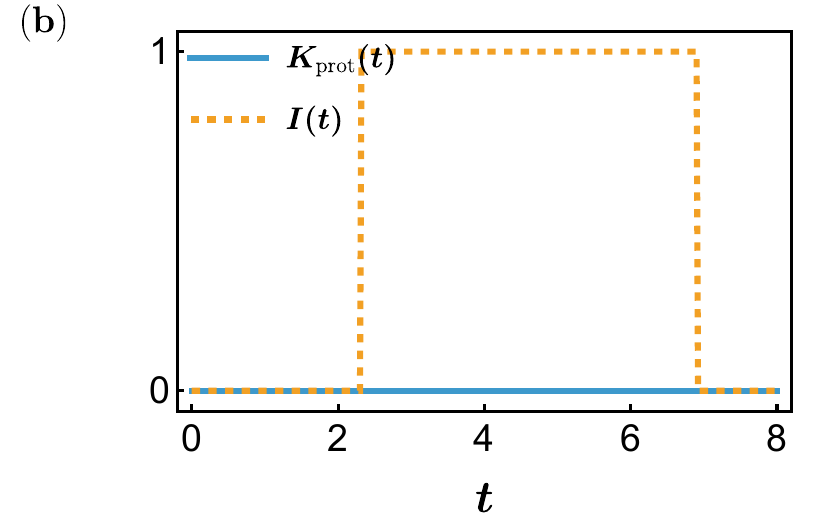}
    \includegraphics[width=0.48\linewidth]{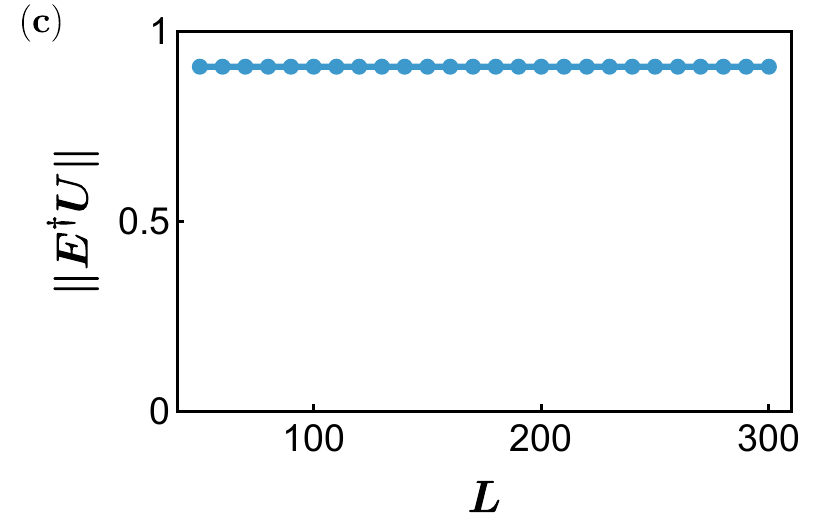}
    \includegraphics[width=0.48\linewidth]{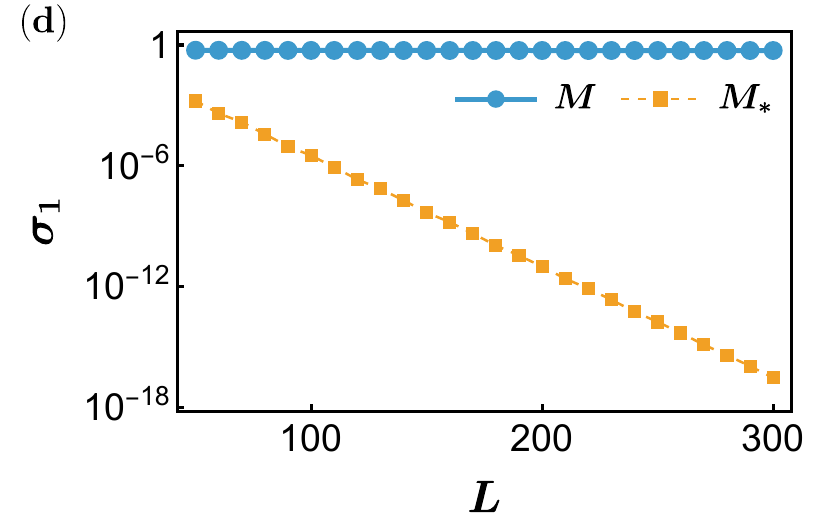}
    \caption{Same as Fig.~\ref{figure1}, but for the reverse quench from $\nu_i=2$ to $\nu_f=1$, corresponding to protocol (f) in Table~\ref{table}. The finite overlap in panel (c) and the distinct finite-size scaling of the smallest singular values in (d) indicate the removal of DZMs by the boundary correction $\delta\tilde{M}(t)$. The system size is $L=300$ in panels (a) and (b), and the time is fixed at $t=4$ in panels (c) and (d).}
    \label{figure2}
\end{figure}

We next consider the reverse quench from $\nu_i=2$ to $\nu_f=1$ specified by protocol (f) in Table~\ref{table}. Although the sufficient condition in Eq.~\eqref{eq:DZM_sufficient_condition} is no longer satisfied, the emergence of DZMs remains possible depending on the specific quench parameters. For the parameters considered here, as shown in Fig.~\ref{figure2}(a), there are no singular values that remain close to zero over a finite time interval, indicating the absence of DZMs. This observation is consistent with Fig.~\ref{figure2}(b), where $K_{\mathrm{prot}}(t)=0$ throughout the time range shown, although the dynamical winding number $I(t)$ is nonzero between the first two critical times. In particular, $I(t)=1$ in this time interval, such that $\nu_i I(t)>0$. The initial edge modes and the index-protected left singular zero modes of the auxiliary Loschmidt matrix localized at the same boundary therefore carry the same chirality, allowing them to couple. As shown in Fig.~\ref{figure2}(c), the overlap $\|E^\dagger U\|$ remains finite and nearly independent of the system size. The effect of this coupling is further illustrated in Fig.~\ref{figure2}(d). While the smallest singular value of $M_*(t)$ decays exponentially with $L$, that of $M(t)$ approaches a finite value, demonstrating that DZMs of the auxiliary Loschmidt matrix are removed by the boundary correction. The comparison between the forward and reverse quenches highlights the crucial role of chirality in determining the survival of DZMs in the presence of initial edge modes.

\begin{figure}
    \centering
    \includegraphics[width=0.48\linewidth]{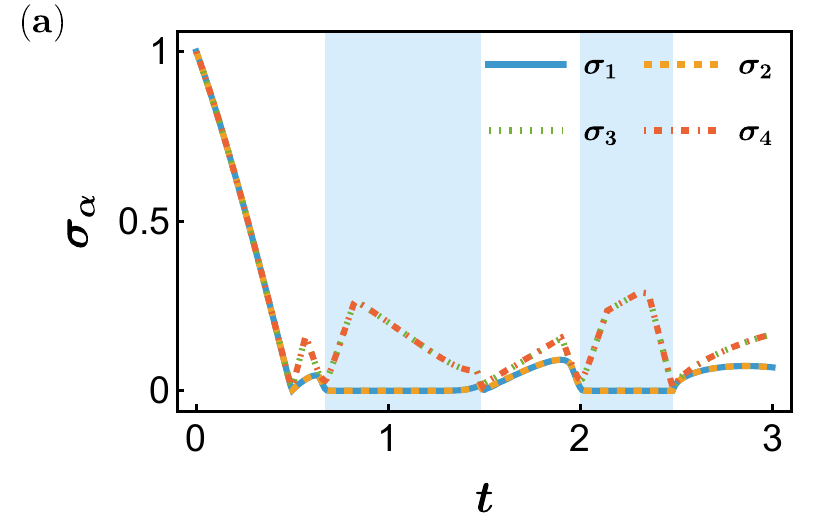}
    \includegraphics[width=0.48\linewidth]{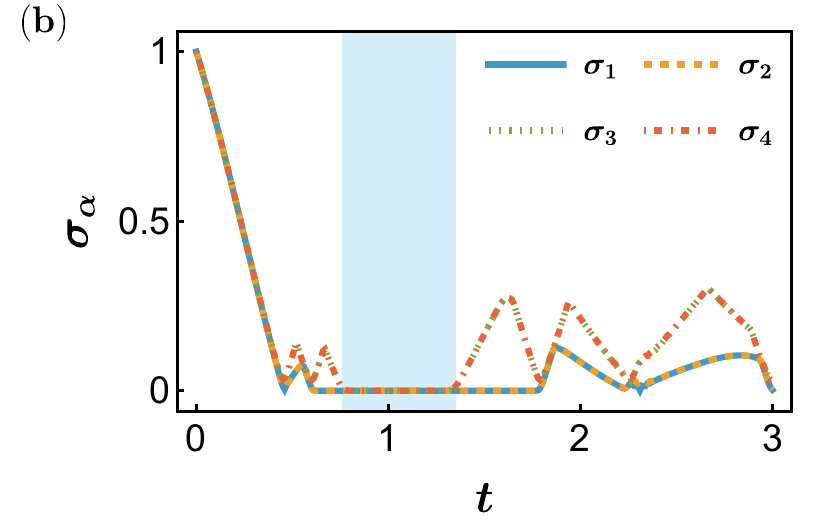}
    \includegraphics[width=0.48\linewidth]{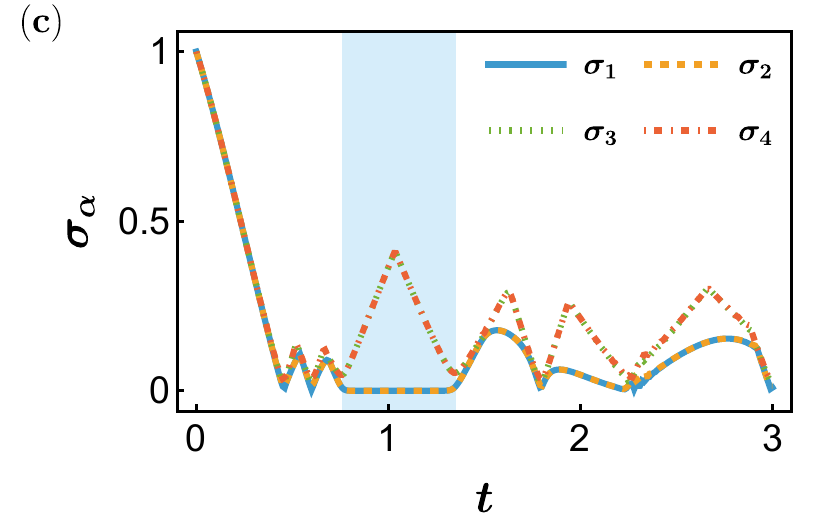}
    \includegraphics[width=0.48\linewidth]{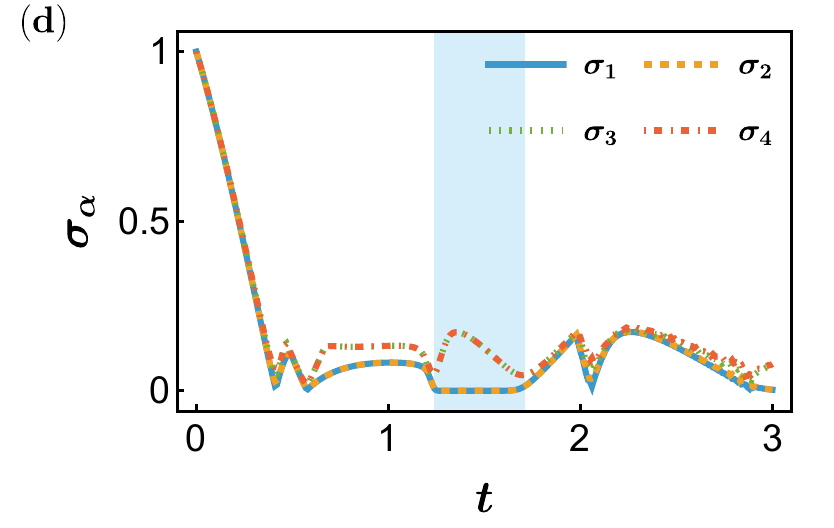}
    \caption{Time evolution of the four smallest singular values of the Loschmidt matrix $M(t)$ under OBC for quench protocols (a)--(d) listed in Table~\ref{table}. The shaded regions indicate the time intervals in which $K_{\mathrm{prot}}(t)$ attains its maximum value, corresponding to two, four, two, and two protected DZMs in panels (a)--(d), respectively. The system size is $L=300$.}
    \label{figure3}
\end{figure}

We further verify Eq.~\eqref{eq:maximum_DZMs} by considering six representative quench protocols summarized in Table~\ref{table}. The four smallest singular values of the Loschmidt matrix for protocols (a)--(d) are shown in Fig.~\ref{figure3}, while protocols (e) and (f) correspond to the quenches discussed previously in Figs.~\ref{figure1} and~\ref{figure2}, respectively. The shaded regions in Fig.~\ref{figure3} indicate the time intervals during which $K_{\mathrm{prot}}(t)$ attains its maximum value. For all six protocols, the numerical results are consistent with the analytical prediction of Eq.~\eqref{eq:maximum_DZMs}.

It is noteworthy that protocols (a), (c), and (d) exhibit two DZMs despite $|\nu_f|\leq|\nu_i|$, confirming that Eq.~\eqref{eq:DZM_sufficient_condition} provides a sufficient but not necessary condition for the emergence of DZMs. In particular, for protocol (d), both pre- and postquench Hamiltonians have the same winding number with $\nu_i=\nu_f=2$. Nevertheless, the presence of four critical momenta gives rise to two protected DZMs. These results demonstrate that the emergence of DZMs is governed jointly by the static winding numbers and the number of critical momenta, and can occur even in the absence of a change in the equilibrium topological invariant.

\subsection{Class AIII}

By introducing complex hopping amplitudes into the extended SSH model in Eq.~\eqref{eq:ESSH}, one can break time-reversal symmetry while preserving chiral symmetry, thereby realizing symmetry class AIII. We now consider quench protocols in this complex extended SSH model. 

\begin{figure}
    \centering
    \includegraphics[width=0.48\linewidth]{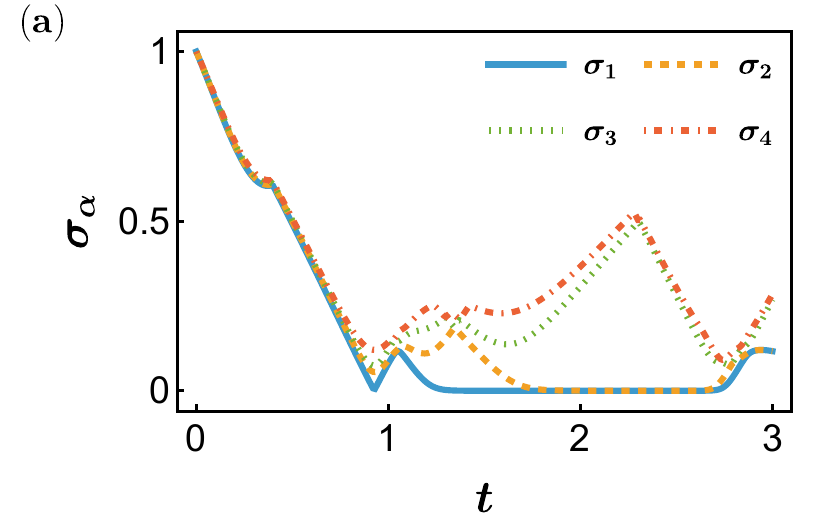}
    \includegraphics[width=0.48\linewidth]{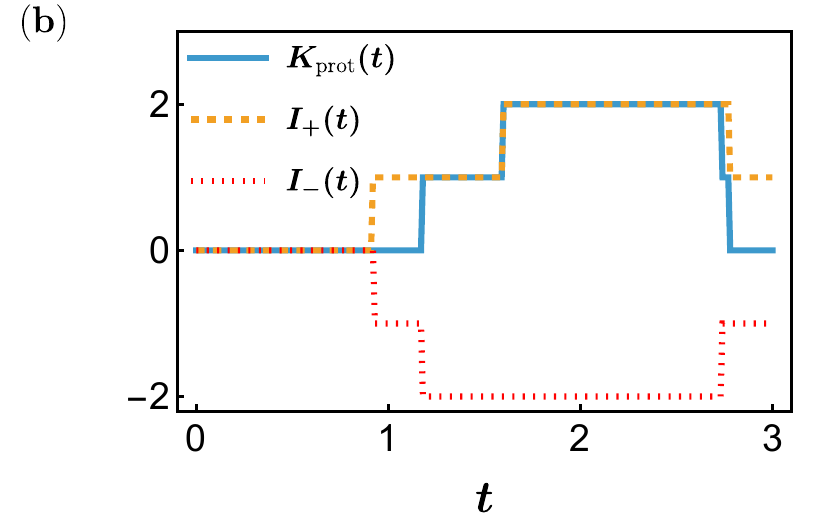}
    \caption{Emergence of DZMs following a quench from $(t_c,t_d)=(-0.5,1.5)$ to $(-2+0.5\ii,-0.5)$ in the extended SSH model in class AIII. (a) Time evolution of the four smallest singular values of the Loschmidt matrix $M(t)$ under OBC. (b) The corresponding dynamical winding numbers $I_\pm(t)$ and the number of protected DZMs $K_{\mathrm{prot}}(t)$. The system size is $L=300$.}
    \label{figure4}
\end{figure}

We first consider a quench from $(t_c,t_d)=(-0.5,1.5)$ with $\nu_i=1$ to $(t_c,t_d)=(-2+0.5\ii,-0.5)$ with $\nu_f=-1$. In Fig.~\ref{figure4} we show the four smallest singular values of the Loschmidt matrix and the corresponding dynamical winding numbers $I_\pm(t)$ together with $K_{\mathrm{prot}}(t)$, respectively. As expected, $I_+(t)=-I_-(t)$ does not hold in general due to the absence of time-reversal symmetry. Nevertheless, $K_{\mathrm{prot}}(t)$ given by Eq.~\eqref{eq:generalized_BBC_AIII} precisely reproduces the number of DZMs observed numerically. Interestingly, both one and two DZMs emerge over different time intervals. In contrast to class BDI, where the number of protected DZMs is always even, class AIII allows for an odd number of protected DZMs, since the two chiral sectors can contribute independently to $K_{\mathrm{prot}}(t)$.

\begin{figure}
    \centering
    \includegraphics[width=0.5\linewidth]{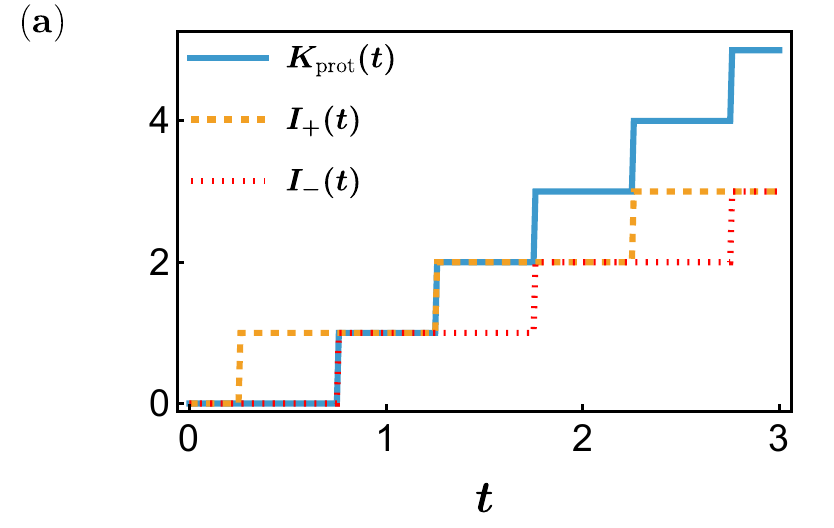}
    \includegraphics[width=0.5\linewidth]{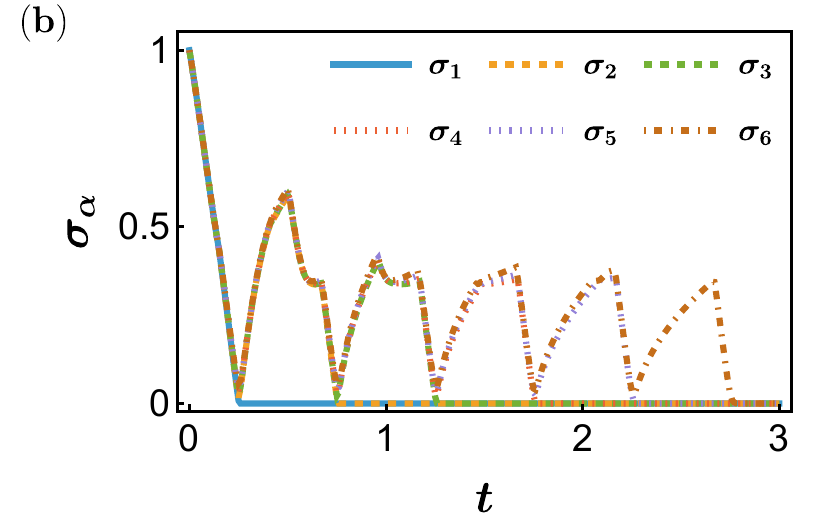}
    \includegraphics[width=0.5\linewidth]{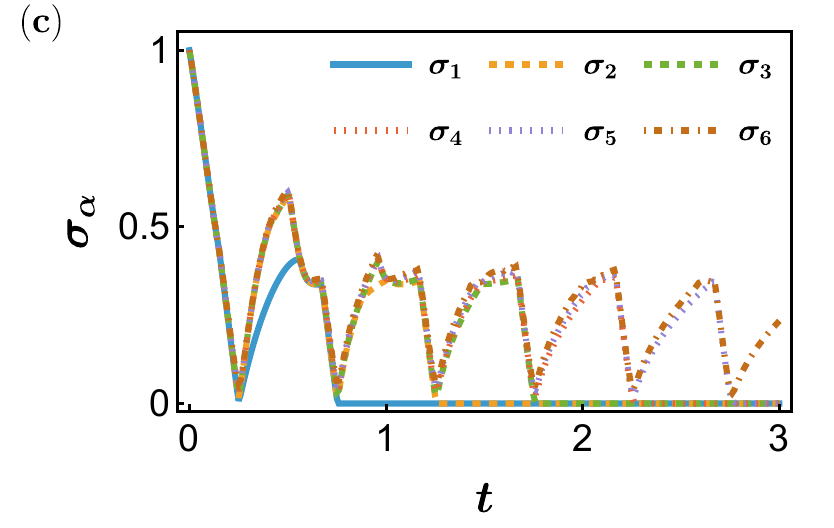}
    \caption{Unbounded growth of DZMs for the quench from $(t_c,t_d)=(-0.5,1.5)$ to $(1+3\ii,-0.5+3\ii)$ in the extended SSH model in class AIII. (a) The dynamical winding numbers $I_\pm(t)$ and the number of protected DZMs $K_{\mathrm{prot}}(t)$. (b),(c) Time evolution of the six smallest singular values of the Loschmidt matrix $M(t)$ under OBC for the same quench protocol but different initial edge-state preparations. The initially occupied edge state is $|e_L\rangle$ in (b) and $0.8|e_L\rangle+0.6|e_R\rangle$ in (c), where $|e_L\rangle$ and $|e_R\rangle$ denote the left and right edge modes of the initial Hamiltonian, respectively. The system size is $L=300$.}
    \label{figure5}
\end{figure}

We then consider a quench from $(t_c,t_d)=(-0.5,1.5)$ with $\nu_i=1$ to $(t_c,t_d)=(1+3\ii,-0.5+3\ii)$ with $\nu_f=0$. This quench protocol illustrates another distinctive feature of class AIII. As shown in Fig.~\ref{figure5}(a), both $I_+(t)$ and $I_-(t)$ increase in a steplike manner while their difference remains bounded. Consequently, the number of protected DZMs $K_{\text{prot}}$ increases with time, consistent with the possibility of unbounded growth discussed in Sec.~\ref{sec:AIII}. We also plot the time evolution of the six smallest singular values in Figs.~\ref{figure5}(b) and (c). Interestingly, we find that the number of DZMs depends on the initial edge-state preparation for this quench protocol. In Fig.~\ref{figure5}(b), we choose the initially occupied edge state to be the one localized at the left boundary. A comparison between Figs.~\ref{figure5}(a) and (b) reveals that whenever DZMs emerge, their number exceeds \(K_{\mathrm{prot}}(t)\) by one throughout the time range investigated. This observation does not invalidate Eq.~\eqref{eq:generalized_BBC_AIII}, which provides a lower bound on the number of DZMs. However, the survival of this additional DZM depends on the choice of the initially occupied edge state. When we choose a superposition of the left and right edge modes instead, the additional DZM is removed, as shown in Fig.~\ref{figure5}(c), and the number of DZMs again coincides with \(K_{\mathrm{prot}}(t)\).

\section{Conclusion}
\label{sec:conclusion}


In this work, we have generalized the bulk-boundary correspondence for the Loschmidt matrix to quenches from topologically nontrivial phases in one-dimensional free-fermion systems with chiral symmetry. We have shown that although the occupation of initial edge modes generally breaks the chiral block-diagonal structure of the modified Loschmidt matrix and can remove DZMs, the chirality mismatch between the initial edge modes and the left singular zero modes provides a mechanism for protecting DZMs. This leads to a lower bound $K_{\mathrm{prot}}(t)$ on the number of protected DZMs that explicitly involves the static winding number of the initial Hamiltonian and the dynamical winding numbers of the Loschmidt matrix, irrespective of the initial edge-state preparation.

By relating the dynamical winding numbers to the critical momenta associated with DQPTs, we have further established that $|\nu_f|>|\nu_i|$ is sufficient for the emergence of DZMs over finite time intervals in both symmetry classes BDI and AIII. This criterion explains the asymmetry in the emergence of DZMs under quench reversal. In class BDI, under the assumption of phase ergodicity, we obtain the maximum number of protected DZMs, $K_{\mathrm{prot}}^{\max}=n_c/2+|\nu_f|-|\nu_i|$, which also reveals that protected DZMs can emerge even for quenches $|\nu_f|\le|\nu_i|$ if there are sufficiently many critical momenta. In class AIII, the two chiral sectors can contribute independently, allowing for an odd number of protected DZMs and the possibility of unbounded growth of $K_{\mathrm{prot}}(t)$ in the thermodynamic limit.

Our numerical calculations for the extended SSH model support these analytical results and further demonstrate that the number of DZMs can depend on the initial edge-state preparation. In particular, additional DZMs beyond the predicted lower bound can be removed by changing the occupation of the initial edge-state subspace while leaving the bulk topological invariants unchanged. Understanding the conditions under which these additional DZMs survive and determining their dependence on the initial edge-state preparation remain interesting questions for future work.

\section*{Acknowledgments}
This work is supported by the National Key Research and Development Program of China (Grant No. 2023YFA1406704) and the NSFC under Grants No. 12474287, No. 12547107, and No. T2121001.

\section*{Data availability}
The data that support the findings of this article are not publicly available. The data are available from the authors upon reasonable request.

\bibliography{bibtex}

\end{document}